\documentclass[letterpaper]{article}
\usepackage{graphicx}
\usepackage{hyperref}
\hypersetup{
    colorlinks=blue,
    linkcolor=blue,
    filecolor=blue,      
    urlcolor=blue,
    }
\usepackage{geometry}
\usepackage{algorithm}
\usepackage{algpseudocode}

\usepackage{caption}
\usepackage{amsmath}

\usepackage[longnamesfirst,sort]{natbib}
\bibpunct[, ]{(}{)}{;}{a}{,}{,}

\title{Dynamics of favoritism, cronyism, nepotism, and impartiality in academia using elementary cellular automata}

\author{Igor Lugo\thanks{Corresponding author: \href{igorlugo@crim.unam.mx}{igorlugo@crim.unam.mx}}\\Universidad Nacional Autonoma de Mexico (UNAM)\\Centro Regional de Investigaciones Multidisciplinarias (CRIM)\vspace{0.5cm}\\ Martha G. Alatriste-Contreras\\Universidad Nacional Autonoma de Mexico (UNAM)\\ Facultad de Economia \vspace{0.5cm}}

\date{Dec 11, 2026}

\begin{document}

\maketitle

\begin{abstract}
Nowadays, the behavior of individuals who promote preferential treatment based on personal relationships rather than merit across different organizational environments is increasingly evident. Such conduct can be described as favoritism, cronyism, and nepotism, which override established procedures and ethical principles. However, despite the presence of these negative behaviors in daily life, there is limited knowledge of the interaction rules governing their generation, persistence, and potential extinction. Therefore, we propose an elementary cellular automaton model that replicates these dynamics and contextualizes them within academic organizations.
Adopting a complex systems approach, we conducted an exploratory analysis comparing the trajectories of baseline scenarios against null models, and computed the Shannon entropy of each to quantify its associated uncertainty. Results suggest that favoritism, as a cultural trait of the majority, is a toxic behavior, producing stable trajectories of variable clusters in which favoritism and impartiality coexist. Conversely, cronyism and nepotism are the most harmful, as they can spread throughout the entire population. Finally, impartiality, as a direct counterweight to favoritism, can prevail if individuals actively resist peer pressure toward favoritism and its variants.

\vspace{0.2cm}
keywords: favoritism, cronyism, nepotism, impartiality, elementary cellular automata, academic organizations

\end{abstract}

\section{Introduction}
In recent years, there has been growing visibility of favoritism across both public and private organizations. This practice involves individuals in positions of authority granting preferential treatment based on personal relationships rather than merit. Unfortunately, this behavior permeates different hierarchical levels of social organizations by distorting recruitment and promotion, eroding trust in leadership, and generating workplace harassment. In this respect, the work of \citet{Bourdieu1986} and \citet{BourdieuandPasseron1990} showed that some educational organizations are institutions that reproduce existing social inequalities by implicitly rewarding the cultural and social capital of individuals from privileged backgrounds. For example, the use of confidential letters in collegiate bodies enables favoritism and its variations by shielding biased decision-making from scrutiny and subordinating divergent opinions to personal interests. Furthermore, the work of \citet{VveinhardtandWłodzimierz2020} showed the presence and persistence of favoritism in public and private sectors in Poland and Lithuania. The work of \citet{TaiwoTemitopeetal2022} validated the negative impact of favoritism on employee outcomes by measuring the subjective well-being, psychological capital, and knowledge hiding behavior. The work of \citet{CakirDogantan2023} suggested that the silence of employees is one common output when the favoritism is actively present in the hotel industry.  However, it is uncertain how widespread and deeply rooted the presence of favoritism---and its specific workplace forms, such as cronyism, which involves favoring friends, and nepotism, which involves favoring relatives or family members---is in academic environments \citep{Khatrietal2006}. Therefore, in this study, we theoretically explore the presence of simple social interaction rules that generate organizational dynamics of favoritism and its variations, as well as the prevalence of impartiality.

The motivation to examine the generation, prevalence, and extinction of favoritism and its variations in academic settings arises from recent real-world events that have challenged the ethical norms and core values of higher education institutions. In particular, reported cases and structural vulnerabilities across various administrative and academic tiers at major public universities highlight how discretionary practices can erode both internal decision-making and public trust. For example, the work of \citet{JimenezAguilar2019} describes a singular logic within UNAM in Mexico that perpetuates the generation and resilience of favoritism, cronyism, and nepotism. Even though the university has a regulatory and ethical framework, authorities and collegiate bodies use legalistic arguments to justify the poor decisions driven by favoritism. Along the same lines, \citet{AytarandCil2025} describe how cronyism affects students in academic programs, who face limited access to resources, a lack of mentorship, and inequitable opportunities. On the side of young academics, they experience career stagnation, job dissatisfaction, and psychological stress. Furthermore, the work of \citet{Dogan2026} suggests that ``nepotism operates not merely as a kinship-based anomaly but as a defensive organizational pathology that mimics meritocratic compliance, ultimately eroding organizational justice.'' Therefore, we are interested in answering the following questions: What are the rules of social interaction that generate stable patterns of favoritism, cronyism, and nepotism? What are the possible rules that can promote the emergence of increasing and stable patterns of impartiality? To answer these questions, we use elementary cellular automata (CA) as introduced by \citet{Wolfram2002}. These computational models offer a simplified framework in which local rules generate rich, complex dynamics, helping uncover fundamental patterns in social interactions \citep{Wolfram2020}. In addition, we explore integrating social science concepts into these CA models. In particular, we focus on literature that defines and examines favoritism, cronyism, and nepotism \citep{Weber1978,Bourdieu1986,Khatrietal2006, WatersandWaters2015,MariaCiucurel2023}. We hypothesize that favoritism and its related forms follow a simple cultural logic of social interaction that generates visible patterns and undermines collective benefit in any social environment. Furthermore, even if favoritism and its related forms are viewed as uncontrollable natural phenomena in social relationships, these behaviors can be reshaped through simple local interaction rules grounded in individual cultural logic related to ethical and acceptable practices. 

To quantify patterns resulting from our proposed CA rules and validate our results, we combine exploratory data analysis based on Shannon entropy with a conceptual model validation framework \citep{Shannon1948,LeekandPeng2015}. Shannon entropy measures the uncertainty levels generated by different social interaction rules, while the validation framework tests the statistical significance of deterministic rules against random null models \citep{GotelliandGraves1996,Farine2017}. Together, these methods show how elementary CA can model complex organizational dynamics around favoritism and identify conditions that promote impartiality. Ultimately, this study models favoritism, cronyism, and nepotism to evaluate their resilience and inform more ethical practices.

This document is organized into five sections. Section two reviews the literature on social theory that identifies local rules of favoritism, cronyism, and nepotism. Section three outlines the materials used in the study. Section four details the construction of the elementary CAs and connects them to foundational social theories and studies. Section five presents the results, and section six discusses the findings and offers concluding remarks.

\section{Literature review}
We cannot deny the pervasive existence of favoritism and its related forms at any scale of social organization. Different types of social relationships can aggravate or conceal this problem, often rationalizing it as a survival strategy \citep{Anderson2007}. However, within academic institutions, favoritism exacerbates unethical conduct and normalizes unfair behavior as standard workplace practice. For example, if the head of a research center obviously favors friends and family members by awarding grants and academic recognition at the expense of merit, growing dissatisfaction among the majority of faculty members can ultimately lead to legal complaints and academic-administrative problems. Therefore, in this section we present fundamental studies that have contributed to understand and measure any type of favoritism and its harmful forms. 

One of the main contributions to understanding favoritism comes from the work of Max Weber \citep{WatersandWaters2015}. Weber conceptualized bureaucracy as a hierarchical organization designed to eliminate arbitrary and biased decision-making through formal rules and merit-based standards. In practice, however, even bureaucracies remain vulnerable to favoritism when informal social networks undermine formal procedures. 
For example, security checkpoints at university entrances are commonly bypassed by individuals who have personal connections with the heads of faculties or institutes, or with security personnel.
By contrast, non-bureaucratic forms of organization---most notably patrimonialism, in which leaders treat public or private institutions as extensions of their personal household and property---are structurally defined by favoritism and personal loyalty. 
For example, this occurs when important administrative procedures, such as application deadlines for postdoctoral scholarships, are ignored by the corresponding dean of graduate studies because a student's doctoral supervisor is the head of the university. 
Other important contribution is the work of \citet{Bourdieu1986} who explains the term ``social capital'' as an exclusive network of mutual acquaintance and recognition. For example, consider a collegial body in which all members graduated from the same university; because of this shared background, they may mutually validate each other's decisions, even when those decisions are unethical. Consequently, traditional organizations rooted in inherited custom and belief routinely prioritize personal loyalty and favors over formal rules and merit-based standards.

In the same line, the presence of cronyism as the practice of giving advantages to friends within a public or private organization is a specific form of favoritism. For example, the work of \citet{Khatrietal2006} describes how the presence of cronyism in corporate governance helps explain the 1997 Asian financial crisis as well as  the major 2002 US corporate scandals. They defined cronyism as ``...a reciprocal exchange transaction where party A shows favor to party B based on shared membership in a social network at the expense of party C’s equal or superior claim to the valued resource.'' 
For example, this occurs when university leaders fail to enforce institutional policies because the individual responsible for workplace violence and academic harassment is a personal friend, and when the coordinator of a graduate program facilitates the approval of a promotion for a professor who is a close friend, while implementing a different mechanism for evaluating another professor who is not a close friend. 
In addition, \citet{Khatrietal2006} identify four essential elements for its existence: unspecified reciprocity \citep{Gouldner1960}, giving favors, shared membership, and cronyist exchange. Therefore, this form of favoritism distorts the benefits of collective coordination to serve personal and third-party interests.

Nepotism as a giving privileges to relatives is a controversial concept, viewed either as a vital survival strategy or as a corrosive practice within social organizations. Based on the former strategy, the work of \citet{VveinhardtandBendaraviciene2022} notes that while ``nepotism and favouritism are considered as a natural phenomenon,'' they ultimately have a negative effect on an organization’s climate and must be reduced and monitored to ensure healthy operations. Thus, although nepotism may emerge as a spontaneous social behavior, it must be regulated across any type of social organization. 
To illustrate this situation, in academic institutions it is common for a married couple of researchers working at the same research center—who both serve on a collegiate body, such as an internal council—to favor each other by allocating postdoctoral positions at the expense of merit.
On the contrary, the work of \citet{MariaCiucurel2023} states that nepotism is harmful to society because it negatively affects the collective benefit in favor of personal interests. In particular, she claims that ``the promotion of relatives or affine in key positions of administration is one of the classic manifestations of the phenomenon of corruption.'' Furthermore, she defines nepotism as ``an abuse of power used to grant certain advantages or favors to relatives or friends, thus doing injustice to others.'' In this line, the work of \citet{Allesina2011} measured the magnitude of nepotism in the Italian academic institutions, and she found that nepotism is a pervasive problem  affecting the quality of advance education. 
To illustrate this, consider a scenario in which the newly appointed head of a faculty demonstrates a commitment to impartiality by acting without bias toward specific individuals or groups, yet the influence of a group of nepotistic academics gradually alters the head’s initial behavior.
Therefore, nepotism is often viewed as a natural or inevitable behavior within any social organization---one that is virtually impossible to eliminate and generates severe negative consequences, such as workplace harassment.

Finally, several influential studies in the social sciences have examined phenomena driven by social interactions using computational modeling approaches. For example, the work of Schelling \citep{Schelling1969, Schelling1978} demonstrated that individuals who consider themselves tolerant toward others can nevertheless generate macro-level patterns of segregation. Similarly, \citet{Axelrod1984,Axelrod1997} showed that when individuals interact more frequently with neighbors who share their beliefs, attitudes, or behaviors, they become more likely to adopt those traits through social influence. More recently, the work of \citet{LugoandAlatristeContreras2026} applied an elementary cellular automaton (CA) to rethink price coordination in economics through the lens of complex systems and computational modeling. Therefore, research on the organizational dynamics of favoritism and its variants can benefit from a parsimonious computational approach grounded in the social sciences.

Consequently, favoritism and its variants are pervasive behaviors in everyday social organizations. However, modeling these behaviors is non-trivial due to the complexity of underlying social interactions. In the following section, we describe the use of elementary CAs to construct and simulate patterns of favoritism---including its variants, cronyism and nepotism---as well as impartiality within the context of academic organizations.

\section{Material}
Based on the work of \citet{Neumann1970} and \citet{Wolfram1983,Wolfram2002}, we model our elementary CA. Building on these frameworks, we implemented a one-dimensional CA in Python using standard scientific computing libraries for modeling, numerical computation, and data analysis---specifically \href{https://numpy.org/}{NumPy} and \href{https://matplotlib.org/}{Matplotlib} \citep{Harrisetal2020,Hunter2007}. In accordance with the principles of transparency, openness, and reproducibility in science \citep{Noseketal2015}, we share the code and data in a public repository titled \textit{Modeling favoritism as a cultural trait in academic environments}.

\section{Method}
Following the work of Wolfram \citep{Wolfram2002, Wolfram2020}, we used an elementary cellular automaton (CA) to simulate favoritism, cronyism, nepotism, and impartiality in academic settings. This is a one-dimensional or array computational model in which the value of each cell is 0 or 1. The updating of each cell depends on its current value and those of its neighbors. After updating the array over a given number of time steps, the resulting sequence displays the dynamics of this CA. We propose five rules that generate and replicate common patterns perceived in real-world situations, as well as a rule of impartiality that generates an ideal scenario that erases favoritism and its various forms:

\begin{enumerate}
	\item Favoritism: a majority rule.
	\item Cronyism: a minority rule of self-interest.
	\item Nepotism: a minority rule of self-interest and dominance.
	\item Cronyism and nepotism: a coercive rule.
	\item Impartiality: a sufficient rule of ethical and acceptable practices.
\end{enumerate} 
These rules follow a hierarchical order, in which the first rule is the most general and the subsequent ones (the second and third) display accumulated and consistent behaviors. The fourth rule combines cronyism and nepotism into a single coercive mechanism. The last rule, impartiality, is sufficient on its own because it guarantees the spread of impartial behavior across the population. All of these rules are described in detail below and illustrated with hypothetical examples from academic organizations.

\subsection{Favoritism: a majority rule}
\begin{figure}[h]
\centering
\includegraphics[width=11.5 cm]{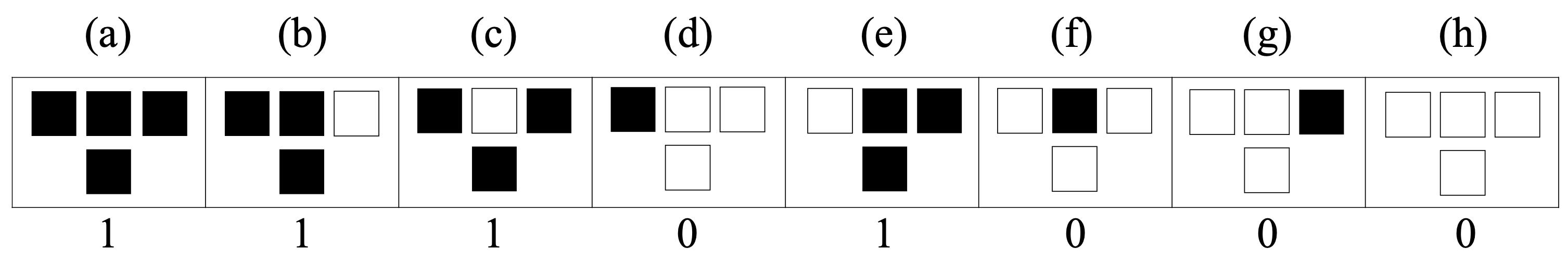} 
\caption{Favoritism as a majority rule. This rule correspond to rule 232 in the Wolfram Atlas.}
\label{favRule}
\end{figure}

Following the work of \citet{Weber1978} and \citet{Bourdieu1986}, we describe favoritism as an emergent behavior that undermines the logic of a hierarchical organization designed to eliminate arbitrary, biased decision-making through formal rules and merit-based standards. This behavior spreads throughout the organization based on the influence of an individual's closest relationships and similar traits \citep{Axelrod1984,Axelrod1997}. Accordingly, we model favoritism using a majority rule, in which a cell's state updates based on whether more than half of the cells in its neighborhood---including the cell itself---share the same attribute. In this setup, left and right neighbors are treated identically, with no directional distinction. A cell value of $1$ represents favoritism, while $0$ represents impartiality. Figure \ref{favRule} illustrates this rule.

Based on this rule (Figure \ref{favRule}), each state is defined as follows:

\begin{enumerate}
	\item [(a)] If a cell shows a favoritism behavior, and both its right and left neighbors show the same behavior, the update of the cell for the next iteration will be a favoritism. There is a total preference alignment of behave as favoritism.
	\item [(b)] If a cell exhibits favoritism, and its left neighbor exhibits the same behavior, the cell will retain its state of favoritism in the next iteration.
	\item [(c)] If a cell exhibits impartiality, and both its right and left neighbors exhibit favoritism, the cell will transition to a state of favoritism in the next iteration.
	\item [(d)] If a cell exhibits impartiality, and its left neighbor exhibit a favoritism conduct, the cell updates to impartiality in the next iteration.
	\item [(e)] If a cell exhibits favoritism, and its right neighbor exhibits the same behavior, the cell will retain its state of favoritism in the next iteration.
	\item [(f)] If a cell exhibits favoritism, and both its right and left neighbors exhibit impartiality, the cell will transition to a state of impartiality in the next iteration.
	\item [(g)] If a cell exhibits impartiality, its left neighbor exhibits impartiality, and its right neighbor exhibits favoritism, the cell will retain its state of impartiality in the next iteration.
	\item [(h)] If a cell exhibits impartiality, and both its right and left neighbors exhibit the same behavior, the cell will retain its state of impartiality in the next iteration.
\end{enumerate}
 
To illustrate this rule, suppose an individual with a strong conviction toward impartiality enters a new academic position at a well-known research institution, where the institution frequently exhibits an environment of favoritism and aligned attitudes. Even if this individual exhibits strong resistance to change, the influence of the majority gradually shapes the individual's behavior until that individual eventually succumbs to favoritism.

\subsection{Cronyism: a minority rule of self-interest}
\begin{figure}[h]
\centering
\includegraphics[width=11.5 cm]{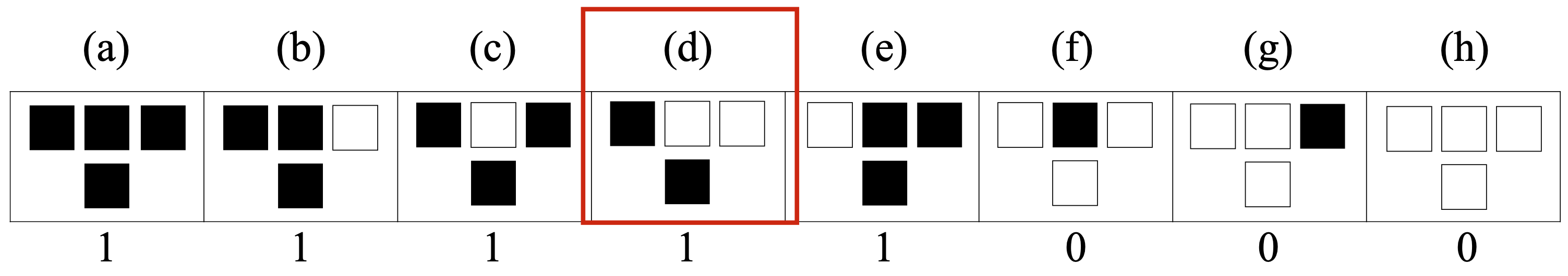} 
\caption{Cronyism as a minority rule of self-interest. The red square shows the combination that was modified with respect to favoritism, Figure \ref{favRule}. This rule corresponds to Rule 248 in the Wolfram Atlas.}
\label{cronyRule}
\end{figure}

Based on the work of \citet{Khatrietal2006}, who suggested that cronyism arises from distinct bases and power-dependence relationships, we specify it as a form of favoritism governed by a self-interested minority rule. Unlike the symmetric favoritism rule, the left neighbor holds a distinct role here: a cell's update depends solely on its current state and that of its left neighbor, which represents a friendship tie. In this model, a cell value of 1 represents cronyism, while 0 represents impartiality. Figure \ref{cronyRule} illustrates this rule.

Based on the assumption that cronyism is a specific form of favoritism---giving privileges to friends regardless of their qualifications or merit---and for ease of reading, we describe only state (d) below, while all other states remain unchanged from the favoritism rule (Figure \ref{favRule}).

\begin{enumerate}
	
	\item [(d)] If a cell exhibits impartiality, and its left neighbor (representing a friendship tie) exhibits cronyism as a form of favoritism, the cell updates to favoritism in the next iteration. In this case, cronyism exerts greater influence than the impartial majority.
	
\end{enumerate}

To illustrate this rule, suppose an individual in a position of power within a well-known university program grants privileges to friends by appointing them to an internal council, thereby validating unethical decisions that serve their own self-interest. The constant presence and encouragement of this behavior spread and reinforce favoritism across all academic and administrative activities.

\subsection{Nepotism: a minority rule of self-interests and dominance}
\begin{figure}[h]
\centering
\includegraphics[width=11.5 cm]{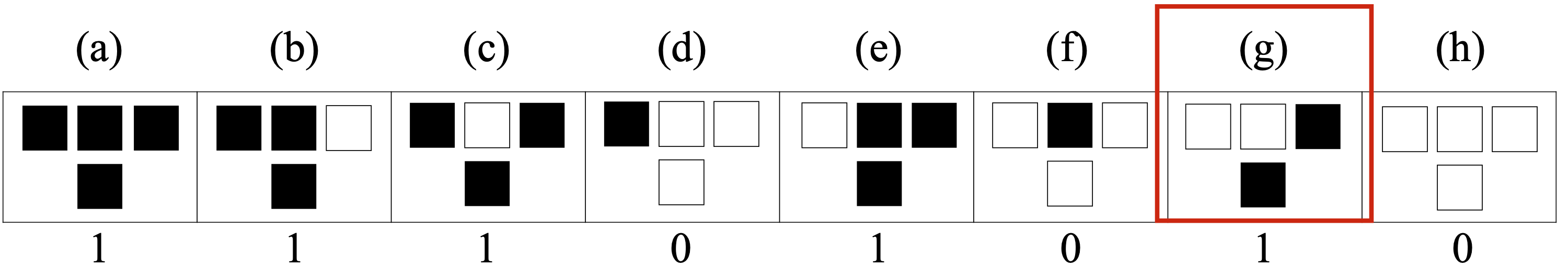} 
\caption{Nepotism as a minority rule of self-interests and dominance. The red square shows the combination that was modified with respect to favoritism, Figure \ref{favRule}. This rule correspond with the rule 234 in Wolfram Atlas.}
\label{nepoRule}
\end{figure}

Following the work of \citet{MariaCiucurel2023}, who describes nepotism as the promotion of relatives into key administrative positions and academic committees, we specify it as a form of favoritism governed by a self-interested, dominance-based minority rule. In this case, the right neighbor holds a distinct role: a cell's update depends solely on its current state and that of its right neighbor, which represents a family tie. In this model, a cell value of 1 represents nepotism, while 0 represents impartiality. Figure \ref{nepoRule} illustrates this rule.

Based on Figure \ref{nepoRule}, we assume that nepotism exerts a similar influence than cronyism. For ease of reading, we describe only state (g) below, as all other states remain unchanged from the favoritism rule (Figure \ref{favRule}).

\begin{enumerate}
	
	\item [(g)] If a cell and its left neighbor (representing a friendship tie) exhibit impartiality, while its right neighbor (representing a family tie) exhibits nepotism as a form of favoritism, the cell updates to nepotism in the next iteration.
	
\end{enumerate}

To illustrate this rule, suppose that the head of a well-known research center grants an academic award to his wife based on family ties rather than merit. If this behavior is constantly repeated, his wife will be nominated for further awards, thereby gaining academic prestige without a genuine, ethical evaluation process.

\subsection{Cronyism and nepotism: a coercive rule}
\begin{figure}[h]
\centering
\includegraphics[width=11.5 cm]{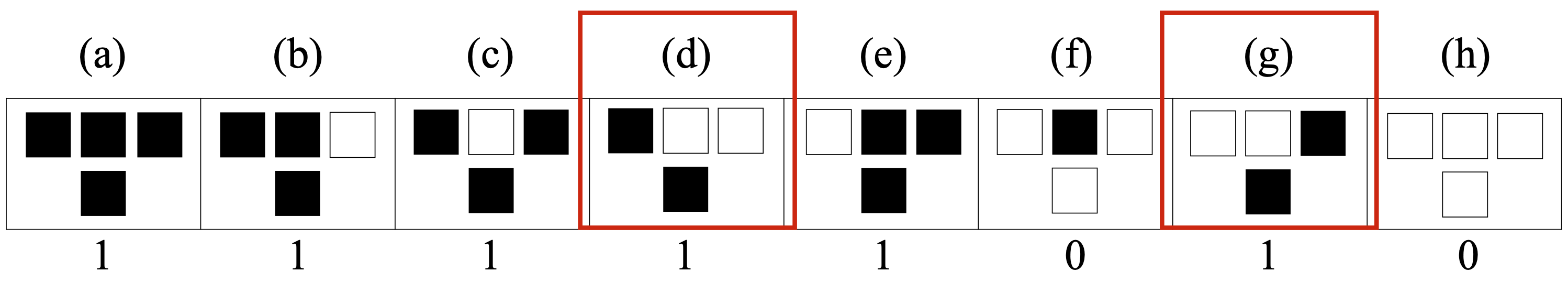} 
\caption{Cronyism and Nepotism. The red square shows the combination that was modified with respect to favoritism, Figure \ref{favRule}. This rule correspond to Rule 250 in the Wolfram Atlas.}
\label{cronyNepoRule}
\end{figure}

In this rule, we use the cronyism and nepotism for exploring the effect of both over the impartiality behavior. In this case, the left and right neighbors show particular distinctions. A cell's update depends on its current state, its left neighbor (representing a friendship tie), and its right neighbor (representing a family tie). In this model, a cell value of 1 represents favoritism, cronyism, and nepotism, and 0 represents impartiality. Figure \ref{cronyNepoRule} illustrates this rule.

Figure \ref{cronyNepoRule} describes a case in which favoritism is reinforced by cronyism and nepotism. For ease of reading, we display only the two states related to (d) and (g) as follows:

\begin{enumerate}
	\item [(d)] If a cell exhibits impartiality, and its left neighbor (representing a friendship tie) exhibits cronyism as a form of favoritism, the cell updates to favoritism in the next iteration. In this case, cronyism exerts greater influence than the impartial majority.
	
	\item [(g)] If a cell and its left neighbor (representing a friendship tie) exhibit impartiality, while its right neighbor (representing a family tie) exhibits nepotism as a form of favoritism, the cell updates to nepotism in the next iteration.
\end{enumerate}

To illustrate this combined rule, suppose an individual in a position of power within a well-known university research center appoints friends and family members to the internal council and key administrative positions. These promotions result in a complete subversion of formal rules and merit-based standards. Consequently, applying this rule can generate a pervasive atmosphere of favoritism.

\subsection{Impartiality: a sufficient rule of ethical and acceptable practices}
\begin{figure}[h]
\centering
\includegraphics[width=11.5 cm]{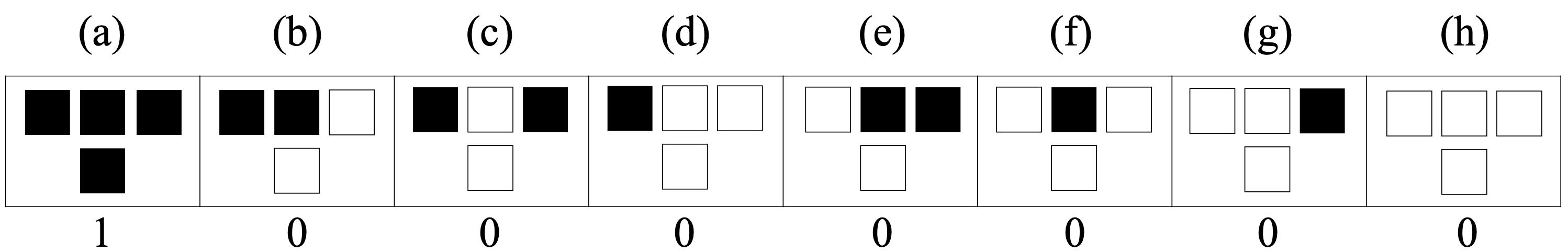} 
\caption{Impartiality rule. This rule correspond to Rule 128 in the Wolfram Atlas.}
\label{breakingRule}
\end{figure}

In contrast to the previous rules governing favoritism and its variants, we propose a simple rule based on a set of states that generates patterns dominated by impartiality. Here, the left and right neighbors are treated identically, with no directional distinction: a cell's update depends solely on the presence of at least one impartial state $0$ in its local neighborhood---either in the cell itself or in its left or right neighbor. As before, a cell value of 1 represents favoritism and 0 represents impartiality. Figure \ref{breakingRule} illustrates this rule.

Figure \ref{breakingRule} describes a case in which favoritism is overshadowed by impartiality. We can explain these rules as follows:

\begin{enumerate}
	\item [(a)] If a cell shows a favoritism behavior, and both its right and left neighbors show the same behavior, the update of the cell for the next iteration will be a favoritism. There is a total preference alignment of behave as favoritism.
	\item [(b)] If a cell exhibits favoritism and at least one of its neighbors exhibits impartiality, the cell updates to impartiality in the next iteration.
	\item [(c)] If a cell exhibits impartiality, and both its right and left neighbors exhibit favoritism, the cell will show the same behavior of impartiality in the next iteration.
	\item [(d)] If a cell exhibits impartiality and at least one of its neighbors also exhibits impartiality, the cell remains impartial in the next iteration.	
	\item [(e)] If a cell exhibits favoritism and at least one of its neighbors exhibits impartiality, the cell updates to impartiality in the next iteration.
	\item [(f)] If a cell exhibits favoritism, and both its right and left neighbors exhibit impartiality, the cell will transition to a state of impartiality in the next iteration.	
	\item [(g)] If a cell exhibits impartiality and at least one of its neighbors also exhibits impartiality, the cell remains impartial in the next iteration.	
	\item [(h)] If a cell exhibits impartiality, and both its right and left neighbors exhibit the same behavior, the cell will retain its state of impartiality in the next iteration.
\end{enumerate}

To illustrate this rule, suppose an individual with a strong conviction toward impartiality enters a new academic position at a well-known research institution, where the institution frequently promotes an environment of impartiality. Even if the individual encounters favoritism in the form of majority pressure, cronyism, nepotism, or a combination thereof, they remain impartial. Consequently, this rule represents a scenario in which the individual is practically immune to favoritism in any form.

Therefore, these rules represent simple mechanisms driven by social interactions that can generate distinct behavioral patterns within an academic organization. Next, we describe the exploratory data analysis that supports our study.

\subsection{Exploratory data analysis}

To examine the organizational dynamics produced by each rule, we conducted an exploratory data analysis based on Monte Carlo simulations across varying initial conditions, alongside Shannon entropy to quantify the uncertainty associated with each deterministic dynamic. This exploratory framework is based on the work of \citet{LugoandAlatristeContreras2026}, and it allows us to evaluate how different initial distributions of favoritism and impartiality influence long-term system trajectories by comparing deterministic simulation outcomes against randomized null models. In the next subsection, we describe this process in detail.

\subsubsection{Shannon entropy}\label{}
This theoretical study uses exploratory data analysis to show novel applications of elementary CAs to the foundations of organizational dynamics of favoritism. We use the Shannon entropy to quantify the degree of order or disorder within these systems \citep{Shannon1948}. Specifically, we apply these well-known CAs to measure the uncertainty associated with the above rules. We compute the Shannon entropy according to the following formula:

\begin{equation}
\label{eq:2}
	H = -\sum_{i=1}^{n} p_{i} log_{2} p_{i}
\end{equation}
where $H$ denotes the entropy, and $p_{i}$ represents the probability of observing cell values $i$ (0 or 1) across the $n$ cells within a given interval. Consequently, higher values of $H$ indicate greater uncertainty. Comparing with the term of ``diversity'', we use ``uncertainty'' for describing entropy \citep{Jost2006}. We characterize entropy using data frequencies rather than the number of bins spanning the data range. Therefore, Shannon entropy serves as a metric for assessing how the theoretical foundations of organizational dynamics generate specific levels of uncertainty associated with favoritism, cronyism, nepotism, and impartiality. For example, equilibrium patterns correspond to low uncertainty, whereas disequilibrium or multiple-equilibrium regimes correspond to high uncertainty.

\subsubsection{Model validation}\label{subsec4}
We conduct a conceptual model validation by comparing specific elementary CA rules related to different initial conditions against distinct null models to test whether these deterministic dynamics deviate from random chance \citep{KerrandGoethel2014}. Using a Monte Carlo simulation framework, we defined three random initial conditions and constructed three corresponding null models to evaluate whether the observed patterns could arise purely by chance. Specifically, these initial conditions represent three scenarios: uniform random initial conditions (50\% for 1 and 50\% for 0), and two biased random initial conditions (70\% for 1 and 30\% for 0, and vice versa, 30\% for 1 and 70\% for 0). Null models are related to binomial distributions across varying values of the success probability parameter $p$ as our baseline model for comparison \citep{MolugaramandRao2017,Lugoetal2025}.
This distribution models the number of successes across a fixed number of independent Bernoulli trials, where each trial follows a discrete probability distribution in which a random variable $X$ takes the value $X = 1$ for success and $X = 0$ for failure. Specifically, we perform a sensitivity analysis across three success probabilities: $p = 0.3$, $p = 0.5$, and $p = 0.7$, corresponding to a $30\%$, $50\%$, and $70\%$ chance of selecting a favoritisms behavior, respectively. For each case, we compare every selected elementary CA rule against the mean of $10,000$ Monte Carlo realizations by computing the Spearman rank correlation coefficient. This correlation analysis assesses the extent to which each deterministic rule deviates from random chance. Ultimately, these three baseline scenarios test whether deterministic CA dynamics resemble a biased or unbiased random process of organizational dynamics related to favoritism, cronyism, nepotism, and impartiality.

\subsubsection{Initial conditions}\label{subsec4}
We used an array of length $100$ with periodic boundary conditions, creating a toroidal topology. Following Wolfram \citep{Wolfram2002}, we initialize the array randomly using a uniform random initial conditions (50\% for 1 and 50\% for 0), and two biased random initial conditions (70\% for 1 and 30\% for 0, and vice versa, 30\% for 1 and 70\% for 0). We then evolve the system over 50 iterations, displaying each step sequentially from top to bottom. Within the context of academic organizations, each iteration can correspond to a timescale of a day or a week \citep{Lugoetal2026a}. After 50 updates, the resulting outputs clearly exhibit stable or unstable patterns, enabling us to calculate the Shannon entropy and validate the model.

\section{Results}
In this section, we present the simulation results for the five proposed rules across three initial condition scenarios: uniform random initial conditions (50\% for 1 and 50\% for 0), and two biased random initial conditions (70\% for 1 and 30\% for 0, and vice versa, 30\% for 1 and 70\% for 0). For each scenario, we examine the dynamics of each deterministic baseline scenario alongside the corresponding statistical validation metrics---the Spearman correlation against binomial null models and the Shannon entropy values. Together, these visual and quantitative results characterize the emergence, stability, and uncertainty of favoritism, cronyism, nepotism, and impartiality under varying organizational starting conditions.

\begin{figure}[h]
\centering
\includegraphics[width=12.5 cm]{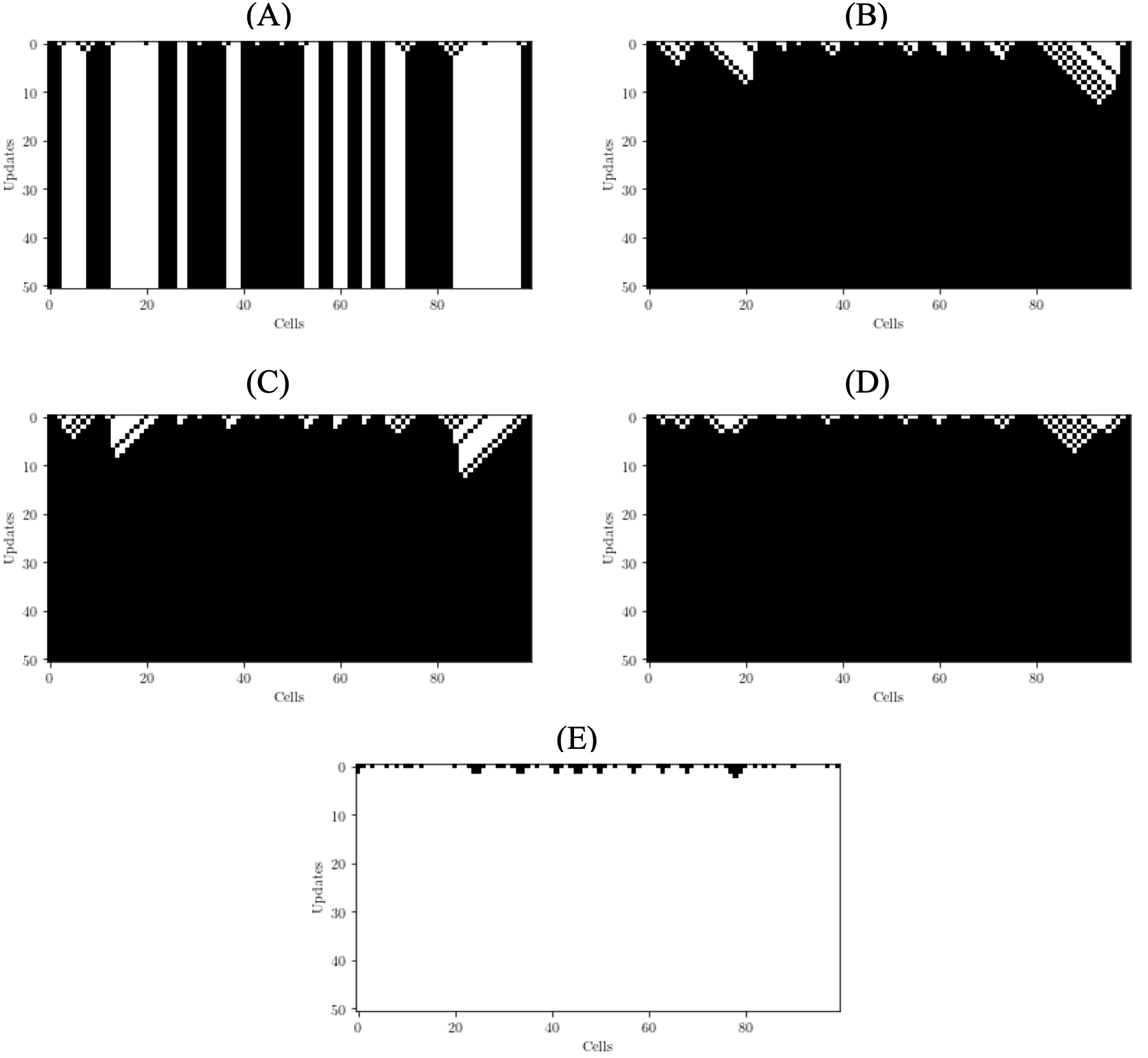} 
\caption{Dynamics of the first scenario with random initial conditions drawn from a uniform distribution. (A) Favoritism, (B) Cronyism, (C) Nepotism, (D) Cronyism and Favoritism, (E) Impartiality. Each panel shows the initial condition generated with a random seed=1 in Numpy library. The evolution of the system is read from top to bottom, where the top row represents the random initial condition and each subsequent row corresponds to a single array update.}
\label{result01}
\end{figure}

We start with the first scenario, which uses uniform random initial conditions (50\% for 1 or 0). These conditions suggest an equal presence of favoritism and impartiality. In this case, we can suppose an academic institution with an equal probability of exhibiting favoritism or remaining impartial. Figure \ref{result01} shows the dynamics of each rule, and Table \ref{nullmodels50} displays the resulting statistics for model validation and entropy values. For simplicity and readability, the captions of the subsequent figures and tables are abbreviated versions of the Figure \ref{result01} and Table~\ref{nullmodels50} captions.

\begin{table}[h]
\centering
\begin{tabular}{|c|c|c|c|c|}
\hline
{\bf Rules}&{\bf p=0.3} &{\bf p=0.5}&{\bf p=0.7} & {\bf Entropy}\\
\hline
(A)&(-0.2401, 0.0895) &(0.2401, 0.0895)&(0.24019, 0.0895) &0.9954 \\
(B)&(-0.2227, 0.1161) &(0.0065, 0.9635)&(-0.0173, 0.9040) &0.2277 \\
(C)&(0.2795, 0.0469) &(0.1140, 0.4253)&(0.1790, 0.2085) & 0.2277\\
(D)&(-0.3175, 0.0231) &(0.1794, 0.2077)&(-0.1239, 0.3861) & 0.1425\\
(E)&(0.2561, 0.0695) &(-0.2882, 0.0402)& (-0.1937, 0.1731) &0.1033 \\
\hline
\end{tabular}
\caption{\label{nullmodels50}{\bf Model validation and entropy of the first scenario (50\% for 0 or 1)}. The columns for $p=0.3$, $p=0.5$, and $p=0.7$ show the probability of success for selecting 1s in a binomial distribution with a fixed number of independent Bernoulli trials. The Entropy column reports values computed from the resulting configurations generated with a random seed=$1$ in the NumPy library. Each tuple reports the Spearman correlation coefficient and its $p$-value between a given rule and our proposed binomial null models based on independent Bernoulli trials. This measure compares the value of each deterministic scenario against the mean number of $0$s across $10,000$ realizations of the null model. The probability mass function of the binomial distribution is given by: $p(N)=\tbinom{n}{N} p^{N}(1-p)^{n-N}$ where $n=$number of trails, $p=$probability of success, and $N=$number of successes. The probability mass function of the Bernoulli distribution is the following: $f(k)=\{1-p \quad if \quad k=0, p \quad if \quad k=1 \}$ for k in $\{0,1\}$, $0<= p <= 1$.
}
\end{table}

We describe each rule in this scenario of equal probability of selecting favoritism and impartiality as follows:

\begin{itemize}
	\item Figure~\ref{result01}(A) displays stable patterns of favoritism and impartiality. After the initial updates, vertical stripes of varying widths emerge, suggesting the formation and stability of favoritism and impartiality clusters. This pattern exhibits simple structures that remain unchanged across most time steps. In addition, the low Spearman correlation in Table~\ref{nullmodels50}(A) suggests that this scenario is statistically different from a random binomial variable. Moreover, the high entropy value indicates a high level of uncertainty. Then, it is difficult to predict the organizational dynamics of different behaviors.
	
	\item Figure~\ref{result01}(B) shows stable patterns and a uniform final state with no further activity. Specifically, after 14 updates, all cells exhibit favoritism. The presence of cronyism spreads favoritism across the entire population, driving the system into a uniform final state. In Table~\ref{nullmodels50}(B), the low Spearman correlation indicates that this scenario is statistically different from a random binomial variable, while the low entropy value reflects minimal uncertainty. Then, it is clear to identify the organizational dynamics of behaviors.
	
	\item Figure~\ref{result01}(C) shows stable patterns and uniform final states with no further activity such as in Figure~\ref{result01}(B). This pattern indicates that after 13 updates, all cells exhibit favoritism. The presence of nepotism in the model spreads favoritism across the entire population, driving the system into a uniform final state. Table~\ref{nullmodels50}(C) indicates that this scenario is statistically different from a random binomial variable, while the low entropy value reflects minimal uncertainty. Then, it is clear to identify the organizational dynamics of behaviors.
	
	\item Figure~\ref{result01}(D) displays stable patterns and uniform final states with no further activity. This pattern indicates that after 5 updates, all cells exhibit favoritism. The presence of cronyism and nepotism reduces the number of updates required for favoritism to spread across the entire population, driving the system into a uniform final state. Table~\ref{nullmodels50}(D) indicates a low Spearman correlation suggesting that this scenario is statistically different from a random binomial variable, while the low entropy value reflects minimal uncertainty. Then, it is clear to identify the organizational dynamics of behaviors.
	
	\item Figure~\ref{result01}(E) displays stable patterns and uniform final states with no further activity. This pattern indicates that after 5 updates, all cells exhibit Impartiality. No matter the presence of favoritism and its forms, the system reduces the number of updates required for impartiality to spread across the entire population, driving the system into a uniform final state. Table~\ref{nullmodels50}(E) indicates a low Spearman correlation suggesting that this scenario is statistically different from a random binomial variable, while the low entropy value reflects minimal uncertainty. Then, it is clear to identify the organizational dynamics of behaviors.

\end{itemize}

\begin{figure}[h]
\centering
\includegraphics[width=12.5 cm]{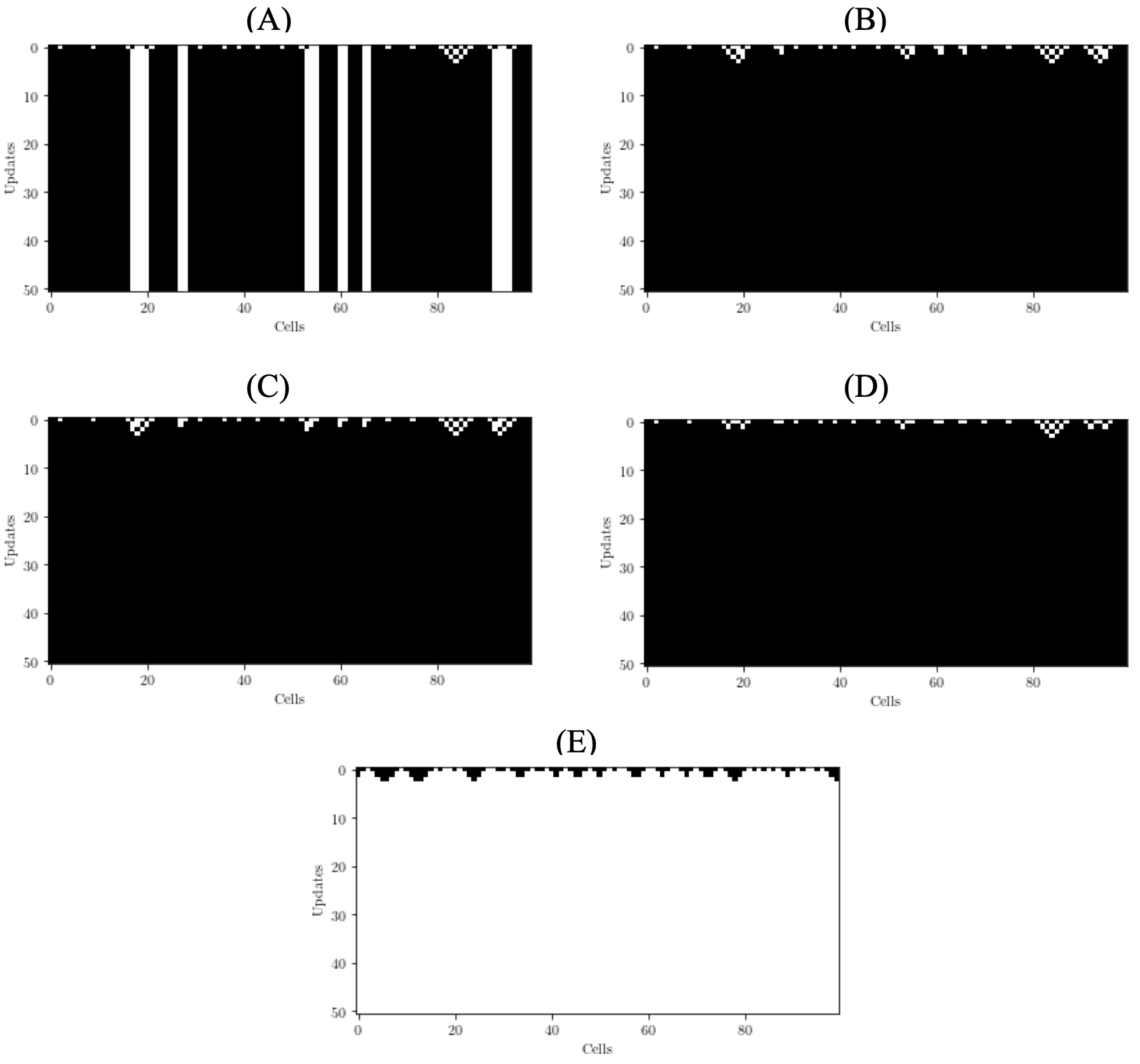} 
\caption{Dynamics of the second scenario with random initial conditions drawn from a bias distribution (70\% for 1 or 30\% for 0).}
\label{result02}
\end{figure}

The second scenario describes a bias distribution in which there is more probability of selecting favoritism (70\% for 1 or 30\% for 0) in the initial condition of each rule. In this case, we can suppose an academic institution with a strong culture of favoritism and its forms. Figure \ref{result02} shows the dynamics of each rule, and Table \ref{nullmodels70} displays the resulting statistics for model validation and entropy values.

\begin{table}[h]
\centering
\begin{tabular}{|c|c|c|c|c|}
\hline
{\bf Rules} &{\bf p=0.3} &{\bf p=0.5} &{\bf p=0.7} & {\bf Entropy}\\
\hline
(A)&(0.0423, 0.7681) &(-0.3057, 0.0291)&(-0.1752, 0.2186) &0.6661 \\
(B)&(0.1063, 0.4575) &(-0.1036, 0.4691)&(-0.0586, 0.6828) &0.0846 \\
(C)&(-0.1651, 0.2467) &(-0.1391, 0.3300)&(-0.0102, 0.9428) & 0.0846\\
(D)&(0.0131, 0.9267) &(-0.1391, 0.3300)&(-0.0654, 0.6483) & 0.0674\\
(E)&(0.1446, 0.3110) &(0.1536, 0.2816)&(0.2769, 0.0491) & 0.1469 \\
\hline
\end{tabular}
\caption{\label{nullmodels70}{\bf Model validation and entropy of the second scenario (70\% for 1 or 30\% for 0)}.
}
\end{table}

We describe each rule in this scenario as follows:

\begin{itemize}
	\item Figure~\ref{result02}(A) displays stable patterns of favoritism and impartiality. After the initial updates, vertical stripes of varying widths emerge, indicating the formation and persistence of stable clusters dominated by favoritism over impartiality. This pattern exhibits simple structures that remain unchanged across most time steps. In addition, the low Spearman correlation in Table~\ref{nullmodels70}(A) suggests that this scenario is statistically different from a random binomial variable. Moreover, the high entropy value indicates a high level of uncertainty. Then, it is difficult to predict the organizational dynamics of different behaviors.
	
	\item Figure~\ref{result02}(B) shows stable patterns and a uniform final state with no further activity. Specifically, after 5 updates, all cells exhibit favoritism. The presence of cronyism spreads favoritism across the entire population, driving the system into a uniform final state. In Table~\ref{nullmodels70}(B), the low Spearman correlation indicates that this scenario is statistically different from a random binomial variable, while the low entropy value reflects minimal uncertainty. Then, it is clear to identify the organizational dynamics of behaviors.
	
	\item Figure~\ref{result02}(C) shows stable patterns and uniform final states with no further activity such as in Figure~\ref{result02}(B). This pattern indicates that after 5 updates, all cells exhibit favoritism. The presence of nepotism in the model spreads favoritism across the entire population, driving the system into a uniform final state. Table~\ref{nullmodels70}(C) indicates that this scenario is statistically different from a random binomial variable, while the low entropy value reflects minimal uncertainty. Then, it is clear to identify the organizational dynamics of behaviors.
	
	\item Figure~\ref{result02}(D) displays stable patterns and uniform final states with no further activity. This pattern indicates that after 5 updates, all cells exhibit favoritism. The presence of cronyism and nepotism reduces the number of updates required for favoritism to spread across the entire population, driving the system into a uniform final state. Table~\ref{nullmodels70}(D) indicates a low Spearman correlation suggesting that this scenario is statistically different from a random binomial variable, while the low entropy value reflects minimal uncertainty. Then, it is clear to identify the organizational dynamics of behaviors.
	
	\item Figure~\ref{result02}(E) displays stable patterns and uniform final states with no further activity. This pattern indicates that after 5 updates, all cells exhibit impartiality. No matter the presence of favoritism and its forms, the system reduces the number of updates required for impartiality to spread across the entire population, driving the system into a uniform final state. Table~\ref{nullmodels70}(E) indicates a low Spearman correlation suggesting that this scenario is statistically different from a random binomial variable, while the low entropy value reflects minimal uncertainty. Then, it is clear to identify the organizational dynamics of behaviors.

\end{itemize}

\begin{figure}[h]
\centering
\includegraphics[width=12.5 cm]{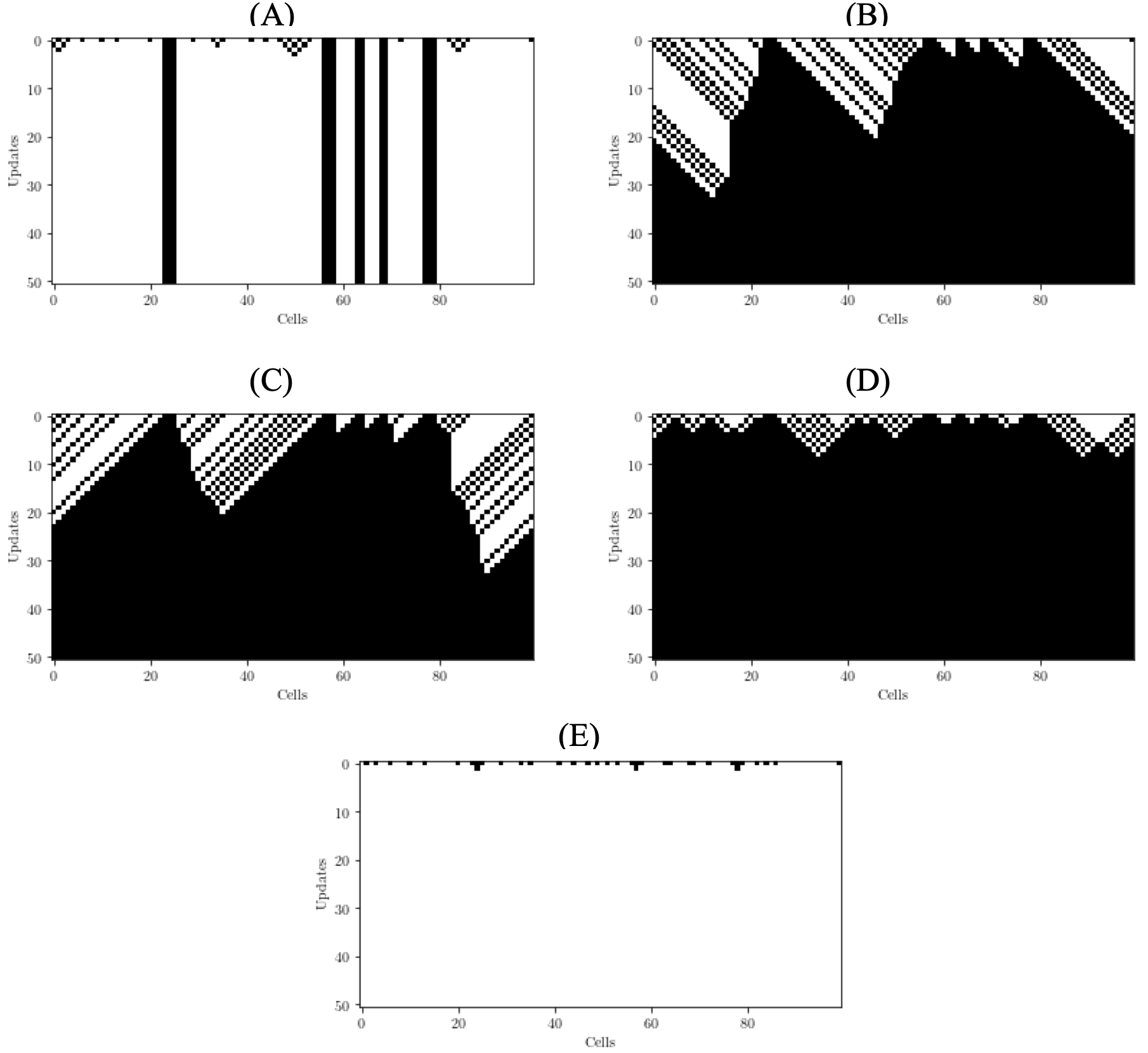} 
\caption{Dynamics of the third scenario with random initial conditions drawn from a bias distribution (30\% for 1 or 70\% for 0).}
\label{result03}
\end{figure}

The third scenario describes a bias distribution in which there is a less probability of selecting favoritism (30\% for 1 and 70\% for 0) in the initial condition of each rule. In this case, we can suppose an academic institution with a strong culture of impartiality. Figure \ref{result03} shows the dynamics of each rule, and Table \ref{nullmodels30} displays the resulting statistics for model validation and entropy values.

\begin{table}[h]
\centering
\begin{tabular}{|c|c|c|c|c|}
\hline
{\bf Rules} &{\bf p=0.3} &{\bf p=0.5} &{\bf p=0.7}& {\bf Entropy}\\
\hline
(A)&(-0.0275, 0.8477) &(-0.1281, 0.3703)&(-0.2734, 0.0521) &0.5749 \\
(B)&(0.0205, 0.8859) &(0.2069, 0.1450)&(0.0082, 0.9542) &0.6403 \\
(C)&(0.1023, 0.4747) &(0.3024, 0.0310)&(0.2327, 0.1003) & 0.6403\\
(D)&(0.3309, 0.0176) &(0.1308, 0.3602)&(0.2404, 0.0892) & 0.2494\\
(E)&(-0.1345, 0.3465) &(-0.2825, 0.0445)&(-0.2421, 0.0868) &0.0605 \\
\hline
\end{tabular}
\caption{\label{nullmodels30}{\bf Model validation and entropy of the third scenario (30\% for 1 or 70\% for 0)}.
}
\end{table}

We describe each rule in this scenario as follows:

\begin{itemize}
	\item Figure~\ref{result03}(A) displays stable patterns of favoritism and impartiality. After the initial updates, vertical stripes of varying widths emerge, indicating the formation and persistence of stable clusters dominated by impartiality over favoritism. This pattern exhibits simple structures that remain unchanged across most time steps. In addition, the low Spearman correlation in Table~\ref{nullmodels30}(A) suggests that this scenario is statistically different from a random binomial variable. Moreover, the high entropy value indicates a high level of uncertainty. Then, it is difficult to predict the organizational dynamics of different behaviors.
	
	\item Figure~\ref{result03}(B) shows stable patterns and a uniform final state with no further activity. Specifically, after 35 updates, all cells exhibit favoritism. The presence of cronyism spreads favoritism across the entire population, driving the system into a uniform final state. In Table~\ref{nullmodels30}(B), the low Spearman correlation indicates that this scenario is statistically different from a random binomial variable, while the high entropy value reflects a high level of uncertainty. Then, it is difficult to predict the organizational dynamics of different behaviors.
	
	\item Figure~\ref{result03}(C) shows stable patterns and uniform final states with no further activity such as in Figure~\ref{result03}(B). This pattern indicates that after 35 updates, all cells exhibit favoritism. The presence of nepotism in the model spreads favoritism across the entire population, driving the system into a uniform final state. Table~\ref{nullmodels30}(C) indicates that this scenario is statistically different from a random binomial variable, while the high entropy value reflects a high level of uncertainty. Then, it is difficult to predict the organizational dynamics of different behaviors.
	
	\item Figure~\ref{result03}(D) displays stable patterns and uniform final states with no further activity. This pattern indicates that after 9 updates, all cells exhibit favoritism. The presence of cronyism and nepotism reduces the number of updates required for favoritism to spread across the entire population, driving the system into a uniform final state. Table~\ref{nullmodels30}(D) indicates a low Spearman correlation suggesting that this scenario is statistically different from a random binomial variable, while the low entropy value reflects minimal uncertainty. Then, it is clear to identify the organizational dynamics of behaviors.
	
	\item Figure~\ref{result03}(E) displays stable patterns and uniform final states with no further activity. This pattern indicates that after 2 updates, all cells exhibit impartiality. No matter the presence of favoritism and its forms, the system reduces the number of updates required for impartiality to spread across the entire population, driving the system into a uniform final state. Table~\ref{nullmodels30}(E) indicates a low Spearman correlation suggesting that this scenario is statistically different from a random binomial variable, while the low entropy value reflects minimal uncertainty. Then, it is clear to identify the organizational dynamics of behaviors.

\end{itemize}

Across all three scenarios, our results reveal clear structural differences among the five rules. While the favoritism rule consistently produces localized, stable clusters in which favoritism and impartiality coexist in different proportions---characterized by significant departure from the null models and high entropy---the cronyism, nepotism, and combined rules drive the system toward rapid, global convergence to uniform favoritism---characterized by significant departure from the null models and low entropy. Conversely, the impartiality rule robustly drives the population toward a uniform state of impartial behavior across initial conditions. In the following section, we discuss the theoretical and practical implications of these emergent patterns for understanding and mitigating preferential behavior within academic organizations.

\section{Discussion}
Elementary CAs are effective tools for analyzing organizational dynamics related to favoritism and its variants in academic organizations. This type of model shows the potential to reproduce real-world social dynamics in which individuals receive preferential treatment based on personal relationships rather than merit. Furthermore, elementary CAs can help identify effective mechanisms that promote impartiality in organizational environments.  

To address our first research question, our proposed rules identify the types of patterns associated with favoritism, cronyism, and nepotism. Among them, the favoritism rule is the most general, generating stable clusters of varying sizes for both favoritism and impartiality across all scenarios. In contrast, the cronyism, nepotism, and cronyism-nepotism rules generate global, stable patterns that converge to a uniform final state with no further activity. To address our second research question, our proposed impartiality rule generates global, stable patterns that converge to a uniform final state of impartial behavior. Therefore, our hypothesis, which describes favoritism and its related forms as a simple cultural logic of social interaction that generates visible patterns and undermines collective benefit in any social environment, is confirmed. Furthermore, even if favoritism and its related forms represent an uncontrolled spread of this negative behavior, eroding organizational justice and ethics, it is possible to promote a culture of justice and ethics grounded in impartiality. 

From a practical perspective, our findings offer concrete guidance for university administrators, policymakers, and academic leaders seeking to safeguard institutional integrity. First, because simple favoritism produces stable clusters that coexist with impartial behaviors, institutions can implement awareness and prevention campaigns to contain localized bias before it becomes entrenched. Second, given the rapid convergence of the system under cronyism and nepotism, organizations should strictly and impartially enforce university regulations. Finally, because our simulations showed that impartiality can prevail across an entire organization only when individuals actively resist pressures toward favoritism, faculty, administrative staff, and researchers must uphold impartiality as a fundamental principle to promote a healthy organizational culture.

Despite providing valuable insights into the organizational dynamics of favoritism and its variants, this study has several limitations that need consideration. First, elementary CA rely on simplified, deterministic, and synchronous update rules, which abstracts away the complex, multi-layered hierarchies and informal networks characteristic of real academic institutions. Second, our analysis relies solely on theoretical simulations rather than empirical data from actual academic organizations, meaning that the resulting dynamics represent theoretical mechanisms rather than calibrated predictions. Future research could address these limitations by incorporating complex network analysis grounded in empirical institutional datasets to extend our findings. In particular, as a standard practice for organizational health, academic organizations should administer a questionnaire every six months to assess perceptions of justice and ethics within the institution. Using this type of data, both theoretical and applied studies can achieve more accurate results.

As a final consideration, everyone is exposed to the dynamics of favoritism, cronyism, and nepotism in public and private academic organizations. The key point here is to understand how dangerous it is to fail to mitigate such behavior or to assume that it has no negative effects on the organization and its individual members. Even in the presence of established procedures and ethical principles, the core challenge lies in enforcing those legal and ethical standards and re-educating such individuals in habits of impartiality.

\subsection{Conclusions}

\begin{itemize}
	\item Elementary CAs can theoretically reproduce the organizational dynamics of favoritism and its variations.
	
	\item Favoritism and its variations are behaviors that can spread almost instantaneously throughout an entire academic organization.
	
	\item Favoritism and its variations are difficult to control or reverse without a substantial and systemic shift in social interactions within the organization.

	\item Academic integrity should serve as the standard for eliminating arbitrary and biased decision-making related to favoritism and its variations in academic organizations.	
	
	
	 
	\item Because of the difficulty in collecting data on favoritism and its variations, as well as the fear of reprisals for reporting and communicating such sensitive issues within academic organizations, a theoretical CA model can be used to study and inform a scientific approach to understanding and preventing these phenomena. 
	

\end{itemize}

\section*{Conflict of Interest Statement}
The authors declare that the research was conducted in the absence of any commercial, financial, or personal relationships that could be construed as a potential conflict of interest.

\section*{Author Contributions}
I.L. and M.G.A-C. conceived the study, developed the theoretical framework, performed the experiments and data analysis, and wrote the manuscript. All authors discussed the results and approved the final version.

\section*{Funding}
No funding was received for conducting this study.

\section*{Data Availability Statement}
The data is exclusive for scientific purposes. The code and data generated during this study will be made publicly available upon acceptance for publication in a public repository titled \textit{Modeling favoritism as a cultural trait in academic environments}.



\end{document}